\documentclass{aastex701}

\usepackage{xcolor}

\shorttitle{\bib: a browser interface to BPASS}
\newcommand{\bib}{\texttt{bib}}

\shortauthors{Lyman et al.}

\begin{document}

\title{\bib: a browser interface to BPASS simple stellar populations}

\author[orcid=0000-0002-3464-0642,gname=Joseph,sname=Lyman]{J.~D. Lyman}
\affiliation{Department of Physics, University of Warwick, Gibbet Hill Road, Coventry, CV4 7AL, UK}
\email[show]{J.D.Lyman@warwick.ac.uk}
\correspondingauthor{J.~D. Lyman}

\author[orcid=0000-0002-8770-809X,gname=Elizabeth,sname=Stanway]{E.~R. Stanway}
\affiliation{Department of Physics, University of Warwick, Gibbet Hill Road, Coventry, CV4 7AL, UK}
\email{E.R.Stanway@warwick.ac.uk}

\author[orcid=0000-0002-6853-4055,gname=Conor,sname=Byrne]{C.~M. Byrne}
\affiliation{Department of Physics, University of Warwick, Gibbet Hill Road, Coventry, CV4 7AL, UK}
\email{Conor.Byrne@warwick.ac.uk}

\author[orcid=0000-0002-1722-6343,gname=Jan,sname=Eldridge]{J.~J. Eldridge}
\affiliation{Department of Physics, University of Auckland, Private Bag 92019, Auckland, New Zealand}
\email{j.eldridge@auckland.ac.nz}

\begin{abstract}
We present \bib, a web page and API for investigating simple stellar populations (SSPs) built from the Binary Population And Spectral Synthesis (BPASS) suite of stellar models. \bib\ offers code-free investigation of the SSPs for quick-look research and pedagogical use. Post-processing of the spectral energy distributions (SEDs) and synthetic photometry can expedite observation feasibility checking and help demonstrate these astrophysical processes. All BPASS products available for each SSP (e.g. ionising photon rate, supernova rate and star counts) can be visualised and retrieved. A query form and REST API provide access routes to directly obtain specific population data.
\end{abstract}

\keywords{\uat{Stellar populations}{1622} ---
\uat{Stellar evolutionary models}{2046} ---
\uat{Binary stars}{154} ---\\
\uat{Spectral energy distribution}{2129} ---
\uat{Astronomy software}{1855}}

\section{Binary Population and Spectral Synthesis (BPASS)}

The Binary Population and Spectral Synthesis (BPASS) v2.2.1 models \citep{2017PASA...34...58E,2018MNRAS.479...75S} follow the evolution of $\sim$250,000 detailed single and binary stars. 
The simple stellar populations (SSPs) constructed from them are tabulated at 51 age-steps ($\log_{10}({\rm age/yr}) = 6.0{\rm ~to~}11.0$), across 13 metallicities ($Z=10^{-5}{\rm ~to~}0.04$) and sampled from eight distinct stellar initial mass functions (IMF) for single-star and binary evolution. The v2.3 models \citep{2022MNRAS.512.5329B} add SEDs for a further five $\alpha$ composition mixtures ($\Delta\log_{10}(\alpha/{\rm Fe}) = -0.2{\rm ~to~}0.6$) at each metallicity of the fiducial BPASS stellar IMF.

BPASS binary models and populations have been used to interpret the spectra of star-forming galaxies at Cosmic Noon \citep{2016ApJ...826..159S}, determine the ionising output of stellar populations to reconcile reionisation constraints with simulations 
\citep{2016MNRAS.456..485S,2016MNRAS.459.3614M,2018MNRAS.479..994R}, interpret possible Population~III signatures \citep{2012MNRAS.419..479E} and understand transient rates \citep{2022MNRAS.514.1315B}.
\bib\ provides a browser interface to the data products of BPASS, and is available at \url{https://bib.warwick.ac.uk}.

\section{Motivation for \bib}

With the extensive output catalogue of BPASS, quick look analysis or pedagogical demonstration becomes pinned behind a time and skill overhead involving parsing and transforming large datafiles, and making visualisations. Alleviating this issue significantly is the \texttt{hoki} package \citep{2020JOSS....5.1987S}, which abstracts much of the heavy data handling and visualisation tasks via an accessible Python API.

Building on the accessibility enabled by \texttt{hoki} for large or detailed analysis of BPASS, the \bib\ service focusses on a no-code interface for rapid feasibility testing and pedagogical use anywhere with a browser. A common use case is to estimate the brightness of sources using SSPs -- after post-processing for observational effects -- to motivate telescope time requests, or comparing SSPs to existing observations or models. For such cases, rarely is there a need for large scale analysis or data retrieval. Within \bib, data products for a given SSP (including any post-processing effects) can be retrieved via a point-and-click query form or a dedicated API. Some quick-look analysis, such as synthetic photometry, is provided directly in the interface.

\section{Practical usage of \bib}

\begin{figure}
    \centering
    \includegraphics[height=0.26\linewidth]{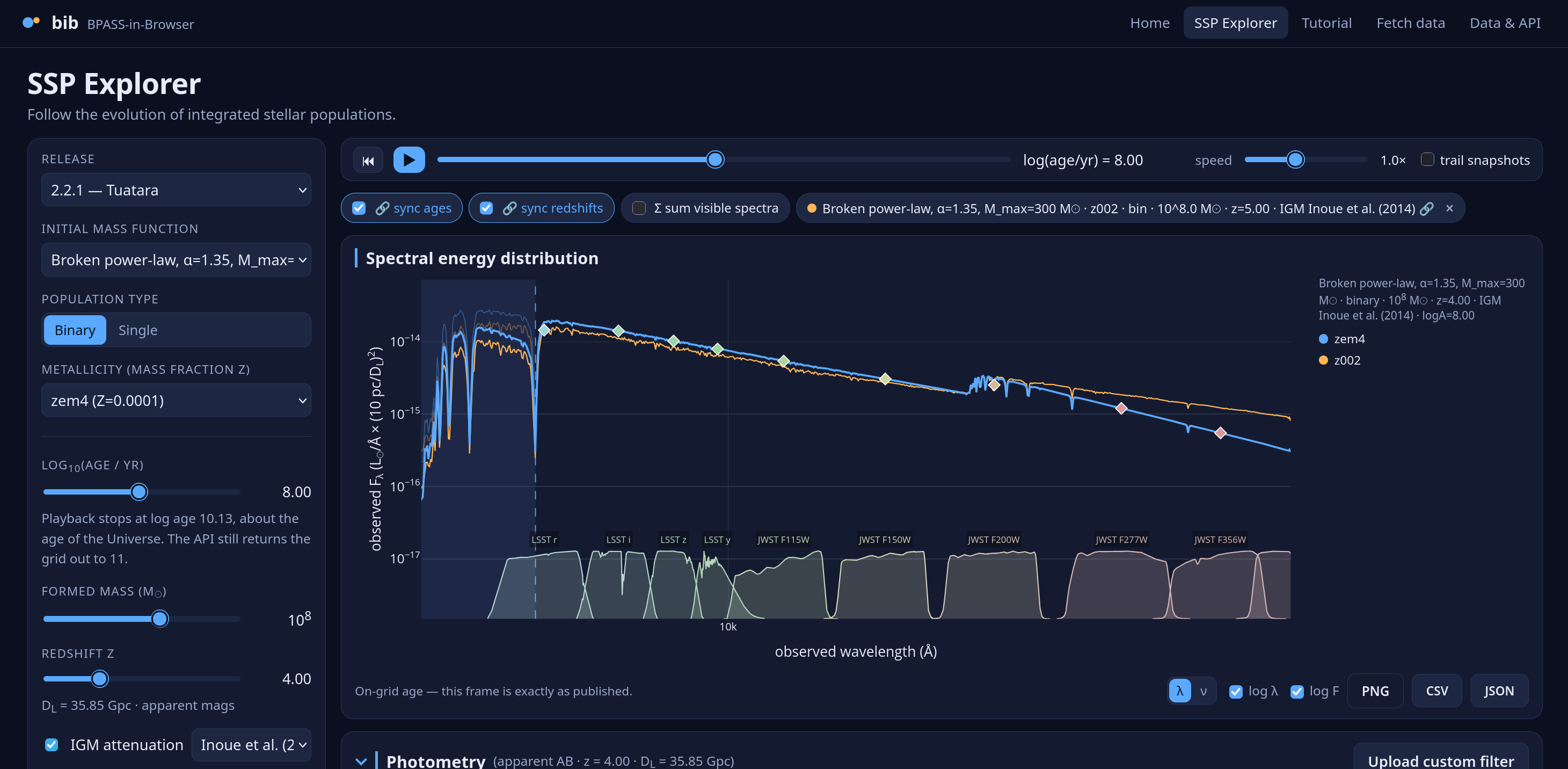}
    \includegraphics[height=0.26\linewidth]{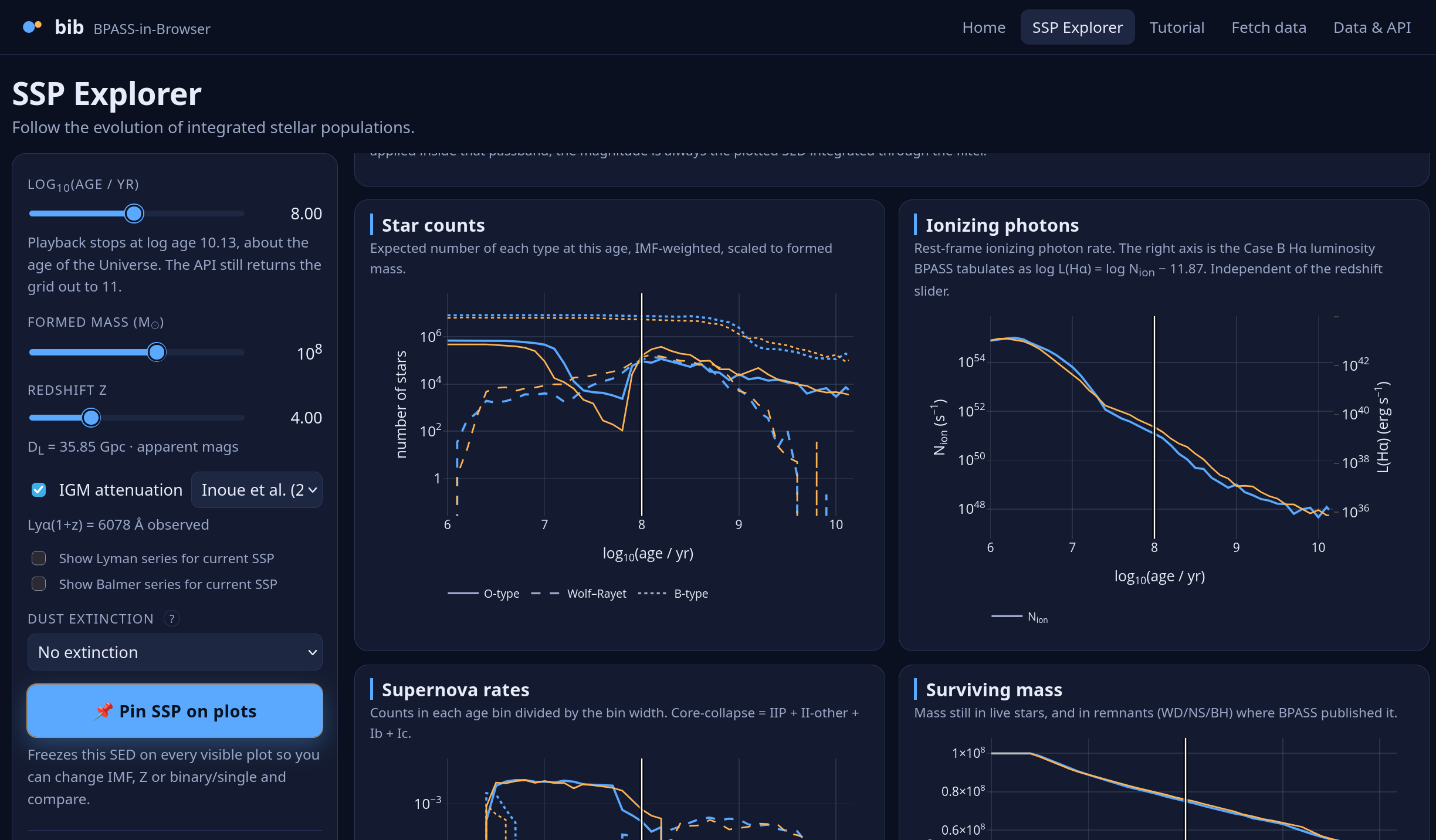}\\
    \vspace{0.09cm}
    \includegraphics[height=0.2742\linewidth]{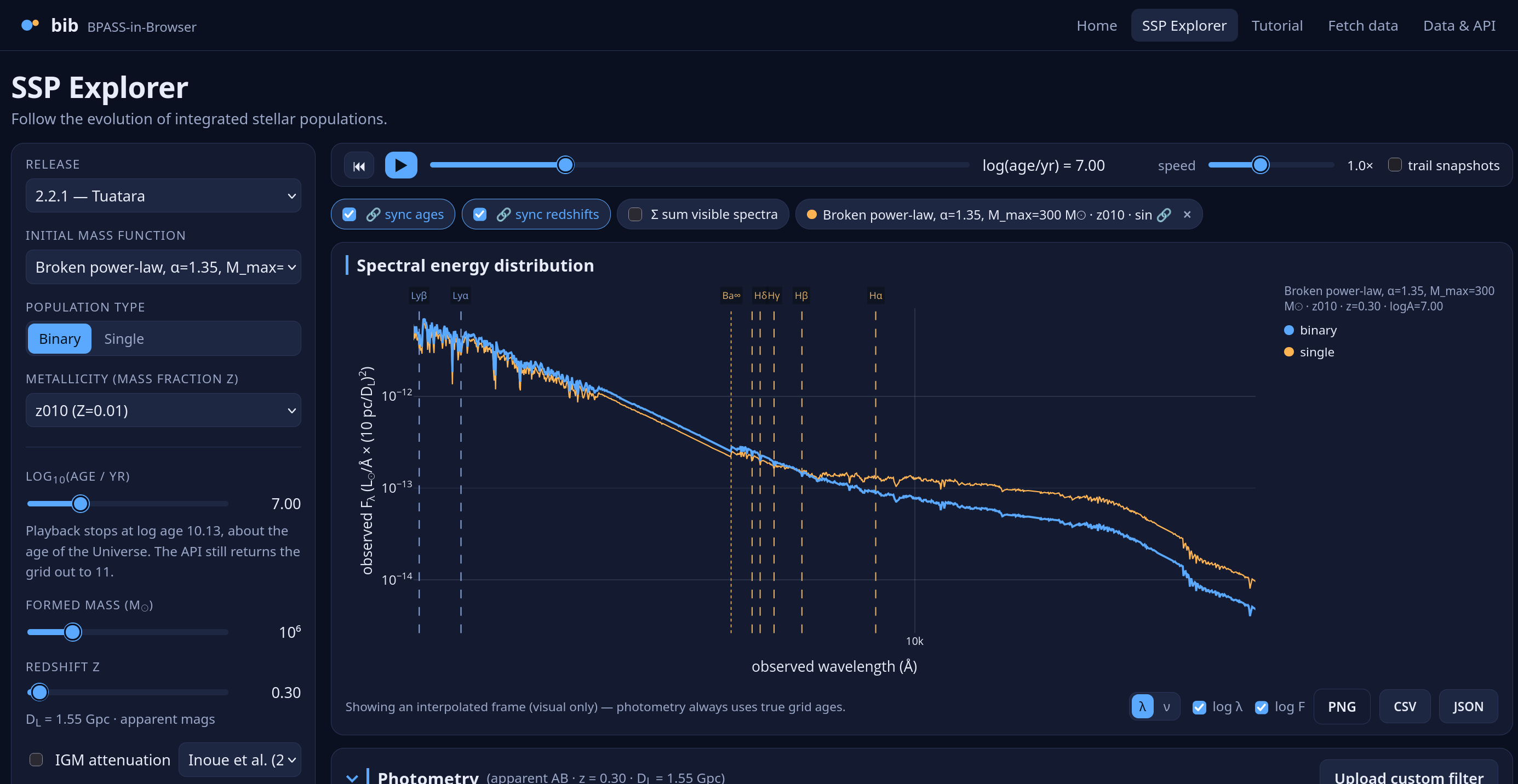}
    \includegraphics[height=0.2742\linewidth]{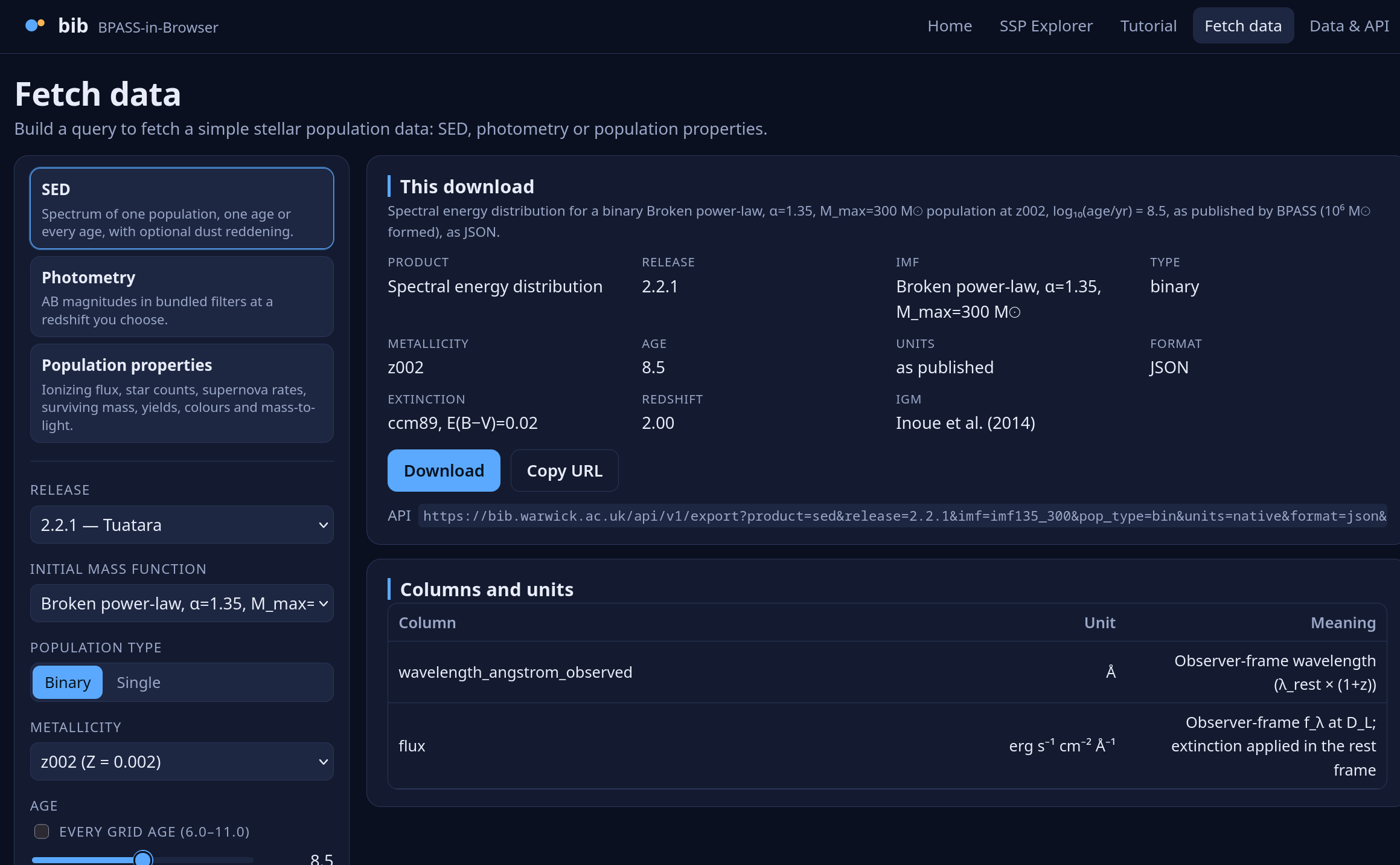}
    \caption{Screenshots of the \bib\ interface. \textit{Top Left:} SSP Explorer visualisation of two $100$\,Myr $z=4$ SSPs with differing metallicities: $Z = 0.002$ (yellow) and $0.0001$ (blue). Combined LSST and JWST photometry is calculated for the latter, with respective transmission profiles shown. The IGM absorption model is shown in the blue shaded region. \textit{Top right:} Population quantities for the same SSPs shown top left with the age of the populations indicated as vertical white lines. \textit{Bottom left:} The effect on the UV-Optical-IR SED of including (blue) or excluding (yellow) binaries within an SSP of $10$\,Myr at $Z=0.01$. Prominent Lyman- and Balmer-transitions are highlighted. \textit{Bottom right:} The query form page to hand-select a stellar population for download in the format of choice.
    }
    \label{fig:bib}
\end{figure}

The \bib\ service is hosted by the University of Warwick and can be accessed from \url{https://bib.warwick.ac.uk}. The source code for the service is released under MIT licence\footnote{\url{https://doi.org/10.5281/zenodo.24503103}}. Example usage screenshots can be seen in Figure~\ref{fig:bib}, with a practical description of the main features below.

\bib\ currently serves an SSP Explorer page that allows for selection of an SSP by BPASS release, stellar IMF, binarity, metallicity (and $\alpha/{\rm Fe}$ if v2.3) and age. The SSPs SED is displayed allowing for a series of post-processing effects. These are, in order of application: i) scaling the amount of mass formed in the population; ii) dust extinction, applied at the rest-frame as a foreground screen using laws in the \texttt{dust\_extinction} package \citep{2024JOSS....9.7023G}; iii) redshifting; iv) transmission of light blue-ward of rest-frame Ly$\alpha$ using a choice of model for the mean IGM transmission \citep{2014MNRAS.442.1805I,1995ApJ...441...18M}.
Photometry is available via photon-weighted synthetic photometry of the post-processed SED, and available in a wide range of filter curves, taken from the SVO Filter Profile Service \citep{2020sea..confE.182R}. A two-column file of wavelength and transmission can be supplied for custom filters.
Multiple spectra can be pinned to the visualisation for immediate comparison. After syncing their ages, one can observe the evolution of the populations through the age of the Universe via the age play bar. Other properties are displayed for all pinned SSPs below the SEDs on the same page.

A tutorial page offers a high-level introduction to stellar population modelling and the choices available in \bib\ for selecting a population and post-processing. A query form and API (\url{https://bib.warwick.ac.uk/api/docs}) provide endpoints to download the data in a desired format.

\section{Summary of \bib}

\bib\ provides a browser-based service for assessing and visualising SSPs in BPASS without the need for downloading and parsing large data files. New BPASS releases will be integrated upon release into the service. There is currently no access afforded to the individual stellar models, although this is a planned future development of \bib. The underlying BPASS models remain under the CC BY-NC 4.0 License\footnote{\url{https://www.bpass.auckland.ac.nz/about/}} and their use should be attributed as instructed on the main \bib\ page.

\begin{acknowledgments}
Generative artificial intelligence was used extensively to help write the \texttt{bib}
software. The visualisation and analysis of data have been checked and tested against the BPASS products and established procedures. Responsibility for the outputs lies with the lead author.
The authors thank the Information and Digital Group at the University of Warwick for the provision of the hosting service. JDL acknowledges support from a UK Research and Innovation Future Leaders Fellowship (UKRI1062).
\end{acknowledgments}

\bibliography{bib}{}
\bibliographystyle{aasjournalv7}

\end{document}